\documentclass[11pt]{article}
\usepackage{jcappub}
\usepackage{booktabs,multirow,placeins,float}

\title{How much of the ultrahigh-energy cosmic-ray flux can come from nearby active galaxies?}
\author{Iu.~Moroz and O.~Kalashev}
\emailAdd{moroz.ius@phystech.edu}
\emailAdd{kalashev@inr.ac.ru}
\affiliation{Institute for Nuclear Research of the Russian Academy of Sciences, 60th October Anniversary Prospect 7a, Moscow 117312, Russia}
\abstract{We constrain the fraction of ultrahigh-energy cosmic rays that each of six active galaxies within 10 megaparsecs (Mpc) could contribute to the 2635 events recorded by the Pierre Auger Observatory at energies of 32 exaelectronvolts (EeV) and above. We use a graph neural network to compare the measured energies and arrival directions with simulations in which one galaxy contributes events and the rest come from an isotropic background with the fitted Auger spectrum. For Centaurus~A the one-sided $2\sigma$ lower bound exceeds 1\% of the sample in every model tested, after accounting for all six candidates. The upper bound, taken as the median over five realisations of the turbulent field, is about 8\% or 12\%, depending on the Galactic magnetic field model. For galaxy 4945 in the New General Catalogue (NGC~4945) and for Circinus, the corresponding median upper bounds are about 7--9\%. They are about 2--3\% for NGC~5194 and 1--2\% for NGC~4258. For Messier~81 we obtain no upper bound. Centaurus~A gives the strongest departure from isotropy, reaching $3\sigma$ with the fitted spectrum and about $2.5$--$2.7\sigma$ when the measured energies are randomly paired with isotropic directions drawn according to the Auger exposure. Magnetic deflections allow a single source to produce all three responses in the Centaurus region, so the three bounds describe alternative explanations of the same excess.}

\begin{document}
\maketitle

\section{Introduction}
The radio galaxy Centaurus~A (Cen~A) is only $7^\circ$ away from the Seyfert galaxy NGC~4945. The Pierre Auger Collaboration has reported an excess of ultrahigh-energy cosmic rays (UHECRs) in this region~\cite{Abreu_2022}. A nucleus arriving from either galaxy can be deflected in the Galactic magnetic field by an angle larger than the separation of the two galaxies. What information about the source then survives in the arrival directions of the particles?

Consider first nuclei of the same charge $Z$. As the energy $E$ increases, the rigidity $R=E/Z$ increases and the deflection generally decreases. At a given energy, a proton and a nitrogen nucleus will thus follow quite different trajectories. The regular field shifts and distorts the image of the source, while the turbulent field broadens it~\cite{Farrar_2019,Bister_2024}. Even where two images overlap, the distribution of energies across them may differ. In simulations a neural network can distinguish some of these patterns~\cite{Kalashev_2020,BisterGraph2020,KalashevPshirkovZotov2023}.

We concentrate on nearby galaxies since interactions with background photons limit the distances UHECRs can travel. Evidence for anisotropy comes both from the large-scale dipole and from excesses on intermediate angular scales~\cite{AugerDipole2017Clean,Abreu_2022}. The contribution of individual sources has also been studied in combined analyses of the spectrum, mass composition and arrival directions~\cite{AugerCombined2024,BisterCentaurus2025}.

In this work we consider six nearby active galaxies in turn. For each we ask how many of the events recorded by Auger could have come from this galaxy if all other sources together produced an isotropic flux. We use a graph neural network to compare simulated skies with the data. We use two models of the Galactic magnetic field, the 2024 model of Korochkin, Semikoz and Tinyakov (KST24)~\cite{Korochkin_2025} and the 2012 model of Jansson and Farrar (JF12)~\cite{Jansson_2012}. For each we vary the realisation of turbulence and the spectrum and composition of the particles emitted by the source.

\suppressfloats[t]
\section{Data and simulation model}
\subsection{Event selection and candidates}
We select $N=2635$ events from the public Phase One data of the Pierre Auger Observatory~\cite{Abreu_2022}, with reconstructed energies $E_{\rm rec}\geq32$~EeV and zenith angles up to $80^\circ$. For each candidate, we define its contribution as the fraction $f=n/N$ of selected events originating from that galaxy.

Radio galaxies are long-standing UHECR source candidates because their jets power extended magnetised lobes where shocks can accelerate particles to ultrahigh energies~\cite{MatthewsLobes2019}. In Seyfert galaxies, hard X-ray emission traces accretion onto the central black hole. Proposed mechanisms include energy extraction from magnetic fields near the black hole~\cite{AnjosSeyfert2017} and acceleration at shocks in winds driven by the active nucleus~\cite{EhlertOutflows2025}. We draw the radio galaxies from the catalogue of misaligned active galactic nuclei (AGN)~\cite{CHIARO202077}. The Burst Alert Telescope (BAT) on Swift provides the hard X-ray survey underlying our Seyfert sample. We select type~1.9 and type~2 galaxies with black hole mass estimates from the stellar velocity dispersion sample in the second data release of the BAT AGN Spectroscopic Survey (BASS) and its extension to the 105-month Swift/BAT survey~\cite{2022ApJS..261....2K,KossBASSXXVI2022,OhSwiftBAT2018}.

We focus on nearby active galaxies that could individually contribute an appreciable fraction of the observed UHECR flux. For sources of comparable UHECR luminosity, geometric dilution and propagation losses favour nearby objects. With the adopted distance cut $D\leq10$~Mpc, our sample comprises Cen~A and five Seyfert galaxies (table~\ref{tab:distances}).

After selecting the galaxies by catalogue and distance, we checked whether the acceleration region in each galaxy could confine a nucleus at the cutoff rigidity $R_c$ of each injection scenario. The Hillas criterion~\cite{Hillas1984} requires the Larmor radius of the nucleus in the magnetic field $B$ to be smaller than the size $L$ of the acceleration region. For this estimate we assume $BL=0.05\sqrt{M_{\rm BH}/(10^8 M_\odot)}$~G\,pc, where $M_{\rm BH}$ is the central black hole mass. Under this assumption all six galaxies satisfy the confinement condition in both scenarios.

\begin{table}[t]
\centering\small
\begin{tabular}{rlrrc}
\toprule
Number & Galaxy & $D$ (Mpc) & $V$ (\%) & Reference \\
\midrule
1 & NGC~4945 & 3.4 & 99.98 & \cite{Faucher2026} \\
2 & Cen~A & 3.6 & 99.99 & \cite{Faucher2026} \\
3 & Messier~81 (M81) & 3.6 & 38.03 & \cite{Nguyen2026} \\
4 & Circinus & 4.2 & 99.98 & \cite{LopezRodriguez2026} \\
5 & NGC~5194 & 7.5 & 90.16 & \cite{Csornyei2023} \\
6 & NGC~4258 & 7.6 & 89.11 & \cite{Reid2019} \\
\bottomrule
\end{tabular}
\caption{Galaxies within 10~Mpc. Source distances are rounded to the nearest 0.1~Mpc. $V$ is the fraction of trajectories in the Auger field of view before angular smearing, averaged over both injection models and five realisations of KST24.}
\label{tab:distances}
\end{table}

\begin{figure}[t]
\centering
\includegraphics[width=\linewidth]{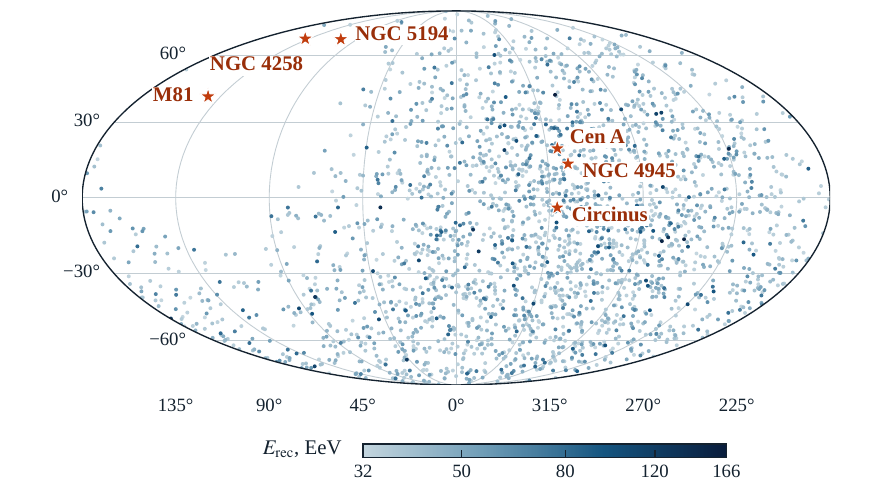}
\caption{Arrival directions of the 2635 Auger events in Galactic coordinates. Colour indicates reconstructed energy in EeV. Stars mark the directions to the galaxies before magnetic deflection. In this Mollweide projection, longitude increases to the left from zero at the centre.}
\label{fig:candidates}
\end{figure}

The catalogue positions of Messier~81 (M81), NGC~5194 and NGC~4258 lie north of the Auger declination limit (figure~\ref{fig:candidates}). We retain these galaxies because Galactic magnetic deflections bring part of each predicted source image into the Auger field of view in both KST24 and JF12. Table~\ref{tab:distances} reports the fractions of simulated trajectories within the field of view for KST24.

\subsection{Source images, spectra and magnetic fields}
To predict the image of a source, we first determine the energies and charges of nuclei reaching the Galactic boundary. We use the high-energy component of two injection scenarios, S1 and S2, from the combined Auger fit to the UHECR spectrum and mass composition \cite{AugerAnkle2023}. Nitrogen carries most of the injected energy in both scenarios. For nuclei of charge number $Z$ the injection spectrum is
\begin{equation}
 Q_Z(E)\ \propto\ E^{-\gamma}\exp\!\left[\min\!\left(0,1-\frac{E}{Z R_c}\right)\right].
 \label{eq:injection}
\end{equation}
The cutoff rigidity $R_c$ sets the energy $Z R_c$ at which the exponential suppression begins. The power law thus extends to higher energies for nuclei of higher charge. Appendix~\ref{app:training} gives the parameters of both scenarios.

We calculate the source and background spectra with SimProp~v2r4~\cite{SimProp2017}, the propagation code used in the combined Auger fit~\cite{AugerAnkle2023}. To propagate nuclei and their fragments, we use the Gilmore model of the extragalactic background light and photodisintegration cross sections from the TALYS nuclear reaction code. We weight the same propagation histories according to the two injection spectra. For the propagation calculation we round each source distance to the nearest 0.1~Mpc. As table~\ref{tab:distances} shows, Cen~A and M81 both have a rounded distance of 3.6~Mpc and hence, for each injection model, the same spectra and composition at the Galactic boundary. Their images differ because the particles traverse different regions of the Galactic magnetic field.

We neglect extragalactic magnetic deflections. For the regular Galactic field we consider the KST24 and JF12 models \cite{Korochkin_2025,Jansson_2012}. We add the JF12 turbulent field \cite{JanssonFarrarRandom2012} with the same parameters in both cases. JF12 also includes a striated component. We calculate source images for five realisations of the turbulent field (R1--R5) in each model, using the seeds listed in table~\ref{tab:network}.

\setcounter{topnumber}{1}

\begin{figure}[t]
\centering
\includegraphics[width=\linewidth]{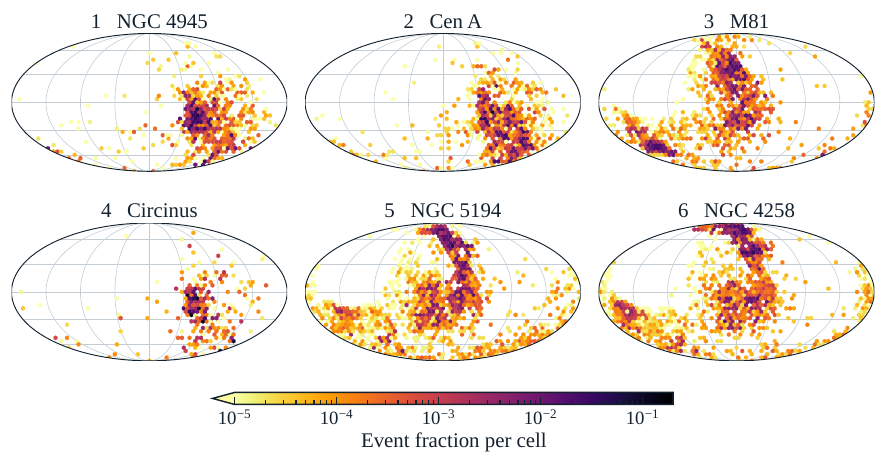}
\caption{Source images in Galactic coordinates for KST24, S1 and realization R4 before angular smearing. Colour gives the event fraction per cell, weighted by exposure and the probability of passing the energy cut. We normalize the weights to unit sum for each galaxy. Projection and orientation follow figure~\ref{fig:candidates}.}
\label{fig:images}
\end{figure}

We use the cosmic-ray propagation code CRPropa~3 \cite{Batista_2016} to backtrack particles from Earth to the Galactic boundary and select trajectories pointing within $1^\circ$ of the source there. The corresponding arrival directions at Earth, weighted by the Auger exposure and the probability of passing the energy cut, form the predicted image (figure~\ref{fig:images}).

\subsection{Why the background spectrum matters}
\label{sec:background}
Suppose that a source has a harder spectrum than the background. A group of events of unusually high energy may then favour this source. If we underestimate the number of high-energy particles in the background, we may overestimate the significance of such a group. We therefore consider the energy distribution separately from the directions, which we draw from an isotropic flux allowing for the Auger exposure.

For the background we assume a source population with uniform comoving emissivity from 1~Mpc to $z=1$. At each energy, we multiply the flux of every nuclear species by the ratio of the Auger spectral fit~\cite{AugerSpectrum2025} to the simulated all-particle spectrum. The common factor preserves the relative abundances at fixed energy, and the overall normalisation cancels in the sampling probabilities. This gives the same background energy distribution W for S1 and S2. Since background directions are sampled independently of energy from the same exposure-weighted distribution, the two scenarios differ only in the simulated source events.

\begin{figure}[t]
\centering
\includegraphics[width=\linewidth]{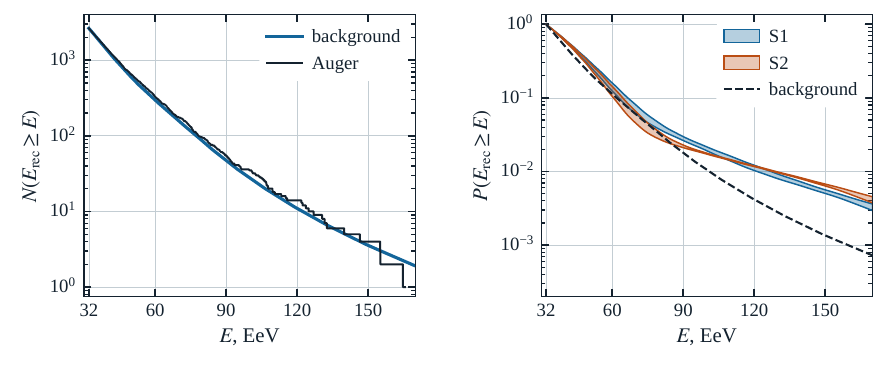}
\caption{Left, number of Auger events above each energy threshold compared with the isotropic background normalised to 2635 events at or above 32~EeV. In both panels, the curve labelled \textit{background} shows the simulated spectrum after reweighting to match the fit to the Auger all-particle spectrum. Right, fraction of events with reconstructed energy above each threshold among those selected at 32~EeV. The dashed line shows the background. For each injection scenario, the band shows the range of these fractions across the five distinct source distances in table~\ref{tab:distances}, before Galactic magnetic transport.}
\label{fig:bg}
\end{figure}

Figure~\ref{fig:bg} compares the reweighted background with the Auger data and the source spectra before Galactic magnetic transport. At a threshold of 100~EeV, both scenarios give a larger fraction of events above threshold than the background at all five source distances. At 80~EeV the background fraction lies within the S2 band. The weights are based on a fit to the published Auger spectrum. For a sample of 2635 events at or above 32~EeV, the reweighted background predicts an average of 592 events at or above 50~EeV, compared with 647 in the observed sample. In section~\ref{sec:sensitivity} we therefore repeat the isotropy test using the observed list of energies for every simulated sky.

\section{Statistical analysis}
\subsection{What does the network measure?}
Consider a sky in which Cen~A contributes 26 of the 2635 events, i.e. about 1\%. Even at this fixed fraction the particles arrive from different directions and with different energies in each simulation. The response of the network to Cen~A will therefore vary from sky to sky. It is this variation that allows us to judge whether the response observed in the data is unusual for a 1\% contribution.

We train the network to distinguish seven classes of skies. One class consists of isotropic background skies. Each of the other six corresponds to one galaxy. For such a sky we draw $n$ events from that galaxy and $N-n$ events from the isotropic background. We label the whole sky with the name of the galaxy. For example, a sky with 26 events from Cen~A and 2609 background events carries the label Cen~A.

The network takes the reconstructed energies and arrival directions of all events in a sky and returns one score for each of the seven classes. Our test statistic $T_i$ for galaxy $i$ is the corresponding component of the softmax output. A large score $T_i$ means that the sky resembles examples the network has learned to associate with galaxy $i$. To translate this score into a bound on the fraction we compare its observed value $t_i$ with simulations for different numbers $n$ of events from that galaxy.

We trained a single network on S1 skies with both magnetic field models. We apply it with the same weights to S1 and S2 (appendix~\ref{app:training}).

\subsection{Testing the background}
We first put $n=0$. How often does the isotropic flux alone give a score as large as $t_i$ or larger? This probability is the one-sided $p$-value for the background. It tells us how often a fluctuation of this size occurs if the sky is isotropic.

For $n>0$ we shall also need the opposite probability, that of obtaining a score as small as $t_i$ or smaller. These two extremes of the distribution are called its tails. We simulate $M_n$ skies, each containing $n$ source and $N-n$ background events. Denoting the score on sky $j$ by $T^{(n)}_{i,j}$, we estimate the two probabilities by
\begin{align}
p_{i,\mathrm{lo}}(n)&=\frac{1+\sum_{j=1}^{M_n}\mathbf{1}\{T^{(n)}_{i,j}\geq t_i\}}{M_n+1},\\
p_{i,\mathrm{up}}(n)&=\frac{1+\sum_{j=1}^{M_n}\mathbf{1}\{T^{(n)}_{i,j}\leq t_i\}}{M_n+1}.
\label{eq:tails}
\end{align}
Each sum counts the skies satisfying the inequality, including ties. Adding one to the count and to the sample size prevents a zero estimate even when none of the simulations reaches the observed extreme. The indices $\mathrm{lo}$ and $\mathrm{up}$ refer to the bounds derived below.

In looking at six galaxies we give a chance fluctuation six opportunities to appear significant. We use Holm's procedure~\cite{Holm1979} to limit the probability of even one false rejection to $\alpha$. We order the six $p_{i,\mathrm{lo}}(0)$ from smallest to largest and compare them successively with $\alpha/6,\alpha/5,\ldots,\alpha$. We stop at the first value exceeding its threshold and retain only the preceding galaxies for which we rejected isotropy.

We use $\alpha=0.02275$ and $0.00135$. For a Gaussian variable these are approximately the probabilities of exceeding the mean by two and three standard deviations, respectively. We use the familiar notation $2\sigma$ and $3\sigma$ for these probabilities without assuming Gaussian scores. We seek lower bounds for galaxies selected at $2\sigma$ and upper bounds for all six.

\subsection{Testing a specified source fraction and deriving bounds}
If almost all skies with a given source fraction yield a lower score than the data, the lower-bound test rejects that fraction as too small. If almost all yield a higher score, the upper-bound test rejects it as too large.

For the bounds we use the same threshold $\alpha/6\simeq0.00379$ for every galaxy, taking $\alpha=1-\Phi(2)$, where $\Phi$ is the cumulative distribution of a standard normal variable. This is the Bonferroni correction~\cite{Dunn1961}. We apply it separately to each tail. Since this is the strictest threshold in Holm's procedure, a galaxy for which the lower test excludes $n=0$ always passes the selection. Appendix~\ref{app:individual} shows what we obtain if we consider one galaxy at a time and use $\alpha$ throughout.

Let $\mathcal A_{i,\mathrm{lo}}$ and $\mathcal A_{i,\mathrm{up}}$ be the sets of source counts $n$ retained by the lower- and upper-bound tests, respectively. Each test retains $n$ if its $p$-value exceeds the chosen threshold. The lower bound is the smallest fraction retained by the lower-bound test, and the upper bound is the largest fraction retained by the upper-bound test:
\begin{equation}
L_i=\min\mathcal A_{i,\mathrm{lo}}/N,\qquad U_i=\max\mathcal A_{i,\mathrm{up}}/N.
\label{eq:inversion}
\end{equation}
We use bisection to obtain the estimates $L_{\rm eval}$ and $U_{\rm eval}$, assuming that each tail probability crosses its threshold at most once as $n$ increases (appendix~\ref{app:numerical}). At each step we test the midpoint of the remaining range of counts and keep the half containing the crossing. If a test retains none of the evaluated counts, the search yields no numerical bound in that direction.

We report the lower and upper bounds separately. If a galaxy contributes only a small fraction of the events, it is more likely to pass the selection when a fluctuation raises its score. Among the skies in which the galaxy is selected, the fraction of intervals that contain the true source fraction therefore depends on the size of that contribution. We have not measured this frequency for the bounds obtained by bisection.

\section{Results}
\setcounter{topnumber}{4}
\subsection{Background compatibility}
Of $998\,400$ isotropic skies with spectrum W, only 144 give a Cen~A score at least as high as that measured by Auger (table~\ref{tab:holm}). Thus $p=145/998\,401\simeq0.000145$. Since this is the smallest of the six values, Holm's correction multiplies it by six, giving $p_{\rm H}=0.000871$. This is below the $3\sigma$ threshold of $0.00135$. NGC~4945 and Circinus also pass the $2\sigma$ test.

How well can we determine such a small probability? The intervals in table~\ref{tab:holm} describe the uncertainty due to the finite number of simulations. In the separate sample of $50\,000$ background skies used for the bounds, the same three galaxies pass at $2\sigma$, but for Cen~A we obtain $p_{\rm H}=0.00168$, just above the $3\sigma$ threshold.

\begin{table}[!t]
\centering\small
\setlength{\tabcolsep}{3pt}
\begin{tabular*}{\linewidth}{@{\extracolsep{\fill}}lrrcr@{}}
\toprule
Candidate & $k$ & $p$ & 95\% Monte Carlo interval for $p$ & $p_{\rm H}$ \\
\midrule
NGC~4945 & 1\,376 & 0.001379 & [0.001306,\,0.001453] & 0.006896 \\
Cen~A & 144 & 0.000145 & [0.000122,\,0.000170] & 0.000871 \\
M81 & 998\,311 & 0.999911 & [0.999890,\,0.999928] & 1.000000 \\
Circinus & 2\,102 & 0.002106 & [0.002016,\,0.002197] & 0.008425 \\
NGC~5194 & 601\,736 & 0.602701 & [0.601740,\,0.603660] & 1.000000 \\
NGC~4258 & 915\,715 & 0.917183 & [0.916640,\,0.917722] & 1.000000 \\
\bottomrule
\end{tabular*}
\caption{Test of isotropy using $998\,400$ background skies with spectrum W. The count $k$ includes skies whose score equals or exceeds the observed score. The Clopper--Pearson interval quantifies Monte Carlo uncertainty in the raw tail probability, and $p_{\rm H}$ is the $p$-value after Holm correction for six candidates.}
\label{tab:holm}
\end{table}

\FloatBarrier

\subsection{Sensitivity to the background model}
\label{sec:sensitivity}
To construct background W, we fit the differential flux published by Auger for the period 2004--2022~\cite{AugerSpectrum2025}. For the arrival directions we use the event catalogue covering 2004--2020~\cite{Abreu_2022}. In each simulated sky we fix the number of events with reconstructed energies at or above 32~EeV to the catalogue value of 2635. The shape of W and the assumed energy resolution then determine the fraction at or above 50~EeV. The model gives $22.47\%$, or 592 events on average, while the catalogue contains 647 such events ($24.55\%$, figure~\ref{fig:bg}). Since the network uses the energy of each event, we test how this difference affects the significance of the Cen~A score.

To test isotropy at the measured energies, we use the procedure proposed by Bister et al.~\cite{BisterGraph2020} for their analysis of 57 events recorded by the Akeno Giant Air Shower Array (AGASA). For each simulated sky we draw 2635 arrival directions from an isotropic flux, taking the Auger exposure into account. We put the 2635 measured energies in random order and assign one to each direction. Every sky then has exactly the observed number of events above any energy threshold. We count how often this random placement of the events on the sky gives a score at least as high as the one observed for each galaxy.

We also check how the result depends on the way we draw directions. In the reference calculation we sample a finite set of directions with replacement, weighting each direction by the Auger exposure. Repeated draws of the same direction can change how often two events occupy the same pixel and hence which events the network identifies as neighbours. We therefore repeat the test by drawing each event's pixel directly from the exposure map. We use both methods with spectrum W and with the measured energies (tables~\ref{tab:holm} and~\ref{tab:stress}).

\begin{table}[!t]
\centering\small
\setlength{\tabcolsep}{3pt}
\begin{tabular*}{\linewidth}{@{\extracolsep{\fill}}llrrr@{}}
\toprule
Directions & Energies & NGC~4945 & Cen~A & Circinus \\
\midrule
Independent pixels & W & 0.00356 & 0.00023 & 0.00469 \\
Finite pool & Measured & 0.02925 & 0.00592 & 0.03105 \\
Independent pixels & Measured & 0.01724 & 0.00322 & 0.01969 \\
\bottomrule
\end{tabular*}
\caption{Holm-adjusted $p_{\rm H}$ for three alternatives to the reference background in table~\ref{tab:holm}. Each row uses $102\,400$ skies, and the Holm correction includes all six galaxies.}
\label{tab:stress}
\end{table}

For Cen~A, using the measured energies raises the Holm-adjusted $p$-value from 0.000871 to 0.00592 when directions are drawn from the finite set. With direct pixel sampling it rises from 0.00023 to 0.00322. Thus, even at the measured energies, the angular distribution gives an unusually high Cen~A score, with a one-sided significance of $2.5\sigma$ and $2.7\sigma$ for the two methods, respectively. For NGC~4945 and Circinus the departure from isotropy at the measured energies reaches $2\sigma$ only with direct pixel sampling. These tests use background events alone. The bounds on the source fractions in table~\ref{tab:bonf} use spectrum W.

\FloatBarrier
\subsection{One source, multiple responses}
\label{sec:joint}
The three galaxies with significant scores against background W have partially overlapping images in KST24 (figure~\ref{fig:images}). To test whether a single galaxy can produce all three responses, we run simulations only in KST24, adding each galaxy in turn to background W as the sole source of anisotropy. We count how often all three scores reach $2\sigma$ after Holm correction across the six candidates and how often all three reach or exceed their observed Auger values.

\begin{figure}[!t]
\centering
\includegraphics[width=\linewidth]{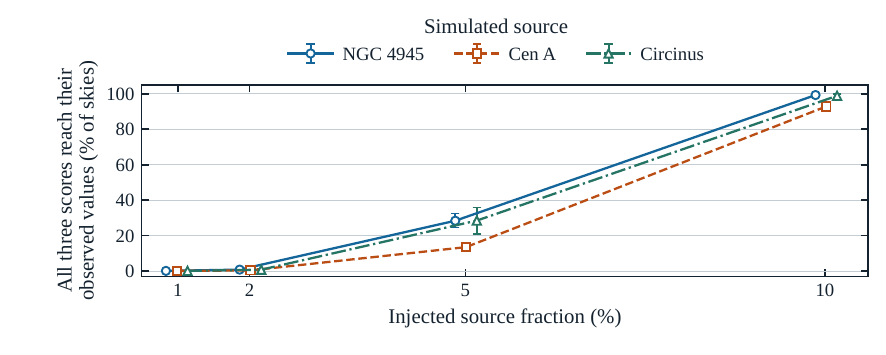}
\caption{Each curve uses the galaxy in the legend as the sole source of anisotropy in KST24 with background W. The horizontal axis gives the fraction of events assigned to that galaxy. The vertical axis gives the percentage of skies in which the scores for Cen~A, NGC~4945 and Circinus all reach or exceed their respective Auger values. Markers and bars show the median and range across S1 and S2 with R4 and R5. Curves are slightly offset horizontally for clarity.}
\label{fig:joint}
\end{figure}

When one galaxy contributes about $1\%$ of the events, all three scores pass Holm screening in only 1--2\% of simulated skies. At a contribution of about $5\%$, this fraction rises to 47--76\%. At that same contribution, all three scores simultaneously reach or exceed their observed Auger values in 13--36\% of skies (figure~\ref{fig:joint}). The ranges span the three galaxies, the two injection scenarios and the two realisations of turbulence. In KST24, each of the three galaxies can produce such a joint response on its own, leaving the source identity unresolved.

\subsection{How many events can come from one galaxy?}
Consider first the possibility that Cen~A alone produces the anisotropy. We assign a fraction of the 2635 events to Cen~A and draw the rest from background W and repeat the calculation for each field and injection spectrum. We then replace Cen~A by each of the other galaxies in turn. For Cen~A, NGC~4945 and Circinus the lower bounds are positive in both field models, for both spectra and in all five realisations of turbulence (table~\ref{tab:bonf}). These are three alternative explanations of the same excess. To estimate simultaneous contributions one would need skies containing several sources.

For each model we order the five bounds and quote the middle value (the median) together with the two extremes. The range shows the sensitivity to the turbulent field. It has no assigned confidence level.

\begin{table}[!t]
\centering\small
\setlength{\tabcolsep}{3pt}
\begin{tabular*}{\linewidth}{@{\extracolsep{\fill}}lllrrrr@{}}
\toprule
 &  &  & \multicolumn{2}{c}{$L_{\rm eval}$ (\%)} & \multicolumn{2}{c}{$U_{\rm eval}$ (\%)} \\
\cmidrule(lr){4-5}\cmidrule(l){6-7}
Candidate & Field & Scenario & Median & Range & Median & Range \\
\midrule
\multirow{4}{*}{NGC~4945} & \multirow{2}{*}{KST24} & S1 & 0.49 & 0.34--0.65 & 8.58 & 8.31--8.92 \\
 &  & S2 & 0.65 & 0.46--0.65 & 8.43 & 8.08--9.11 \\
 & \multirow{2}{*}{JF12} & S1 & 0.34 & 0.34--0.46 & 6.79 & 6.68--7.10 \\
 &  & S2 & 0.34 & 0.30--0.65 & 6.87 & 6.68--7.13 \\
\midrule[0.35pt]
\multirow{4}{*}{Cen~A} & \multirow{2}{*}{KST24} & S1 & 1.94 & 1.59--2.13 & 12.30 & 11.54--12.45 \\
 &  & S2 & 2.01 & 1.94--2.13 & 12.26 & 11.42--12.41 \\
 & \multirow{2}{*}{JF12} & S1 & 1.25 & 1.21--1.44 & 8.39 & 8.24--8.96 \\
 &  & S2 & 1.25 & 1.21--1.44 & 8.39 & 8.24--8.96 \\
\midrule[0.35pt]
M81 & \multicolumn{2}{c}{All combinations} & \multicolumn{2}{c}{---} & \multicolumn{2}{c}{No bound} \\
\midrule[0.35pt]
\multirow{4}{*}{Circinus} & \multirow{2}{*}{KST24} & S1 & 0.34 & 0.19--0.49 & 8.99 & 8.08--10.36 \\
 &  & S2 & 0.46 & 0.23--0.61 & 9.18 & 8.20--10.21 \\
 & \multirow{2}{*}{JF12} & S1 & 0.23 & 0.11--0.30 & 7.06 & 6.00--7.36 \\
 &  & S2 & 0.27 & 0.08--0.38 & 6.98 & 6.03--7.10 \\
\midrule[0.35pt]
\multirow{4}{*}{NGC~5194} & \multirow{2}{*}{KST24} & S1 & \multicolumn{2}{c}{---} & 3.00 & 2.58--3.15 \\
 &  & S2 & \multicolumn{2}{c}{---} & 2.96 & 2.69--3.15 \\
 & \multirow{2}{*}{JF12} & S1 & \multicolumn{2}{c}{---} & 2.39 & 2.01--2.62 \\
 &  & S2 & \multicolumn{2}{c}{---} & 2.31 & 2.01--2.50 \\
\midrule[0.35pt]
\multirow{4}{*}{NGC~4258} & \multirow{2}{*}{KST24} & S1 & \multicolumn{2}{c}{---} & 1.94 & 1.37--3.83 \\
 &  & S2 & \multicolumn{2}{c}{---} & 1.94 & 1.37--4.06 \\
 & \multirow{2}{*}{JF12} & S1 & \multicolumn{2}{c}{---} & 1.10 & 1.02--1.29 \\
 &  & S2 & \multicolumn{2}{c}{---} & 1.06 & 1.02--1.18 \\
\bottomrule
\end{tabular*}
\caption{Bisection estimates of the one-sided bounds on the fraction of detected events from each galaxy with Bonferroni correction at threshold $\alpha/6$. Medians and ranges (minimum to maximum) refer to five turbulence realisations for each field and scenario. A dash marks outputs not selected by Holm. For M81 the upper test rejects even $n=0$, so the search yields no numerical upper bound.}
\label{tab:bonf}
\end{table}

For Cen~A, NGC~4945 and Circinus, JF12 gives tighter upper bounds than KST24 in both injection scenarios, with non-overlapping ranges across the five turbulence realisations. For Cen~A, the median upper bound decreases from about 12\% in KST24 to 8\% in JF12. At fixed field, the median upper bounds for these three galaxies shift by at most 0.2 percentage points between S1 and S2. The available simulations do not resolve a systematic dependence on the injection scenario.

\begin{samepage}
The contributions of NGC~5194 and NGC~4258 are limited to a few per cent of the detected events. For NGC~4258, the weaker upper bound in KST24 realisation R3 coincides with a shift of the predicted image towards negative Galactic latitudes and a weaker classifier response at a fixed source fraction of about $2\%$ in S2.
\par
\end{samepage}

The observed M81 score lies in the lower tail of the isotropic background distribution. It remains unusually low when compared with simulations in which M81 is the sole source of anisotropy at any of the tested fractions, so the test yields no numerical upper bound (appendix~\ref{app:numerical}). Such a low M81 score can arise from anisotropy elsewhere. In KST24 simulations with a $5\%$ contribution from Cen~A, about 10--12\% of skies yield an M81 score at or below the observed value while all three Centaurus-region candidates pass Holm screening at $2\sigma$.

\FloatBarrier
\section{Conclusions}
We estimated how much each of six nearby active galaxies could contribute to the 2635 Auger events at or above 32~EeV. The bounds in table~\ref{tab:bonf} apply to each galaxy in turn, with the other events drawn from an isotropic background whose spectrum follows the Auger fit. If Cen~A alone produces the anisotropy, its one-sided $2\sigma$ lower bound exceeds 1\% in both injection scenarios and in every magnetic field realisation tested. Its median upper bound over five turbulence realisations is 8.4\% in JF12 and 12.3\% in KST24. For NGC~4945 and Circinus the corresponding upper bounds are about 7\% in JF12 and 8--9\% in KST24. For these three galaxies the choice of Galactic field has a larger effect on the upper bound than the choice of injection spectrum.

The same analysis gives tighter constraints for NGC~5194 and NGC~4258. Across the field models and injection spectra, their median upper bounds are 2.3--3.0\% and 1.1--1.9\%, respectively. For M81 the observed score is unusually low even for an isotropic sky. The upper-bound test rejects every contribution tested, including zero, and yields no numerical bound.

Attribution is the main limitation for the three galaxies in the Centaurus region. With the fitted background spectrum, Cen~A shows a $3\sigma$ departure from isotropy after testing all six candidates. Pairing the measured energies at random with directions drawn for an isotropic flux gives about $2.5$--$2.7\sigma$, depending on how the directions are sampled. In KST24, assigning about 5\% of the events to any one of Cen~A, NGC~4945 or Circinus can bring all three scores to their observed values or higher. Estimating how these galaxies share the excess would require a model in which they contribute together.

\acknowledgments
This work was supported by the Russian Science Foundation grant \mbox{25-12-00111}.

\appendix
\section{Network architecture and training}
\label{app:training}
We draw background energies from W, including energies below 32~EeV, and apply the cut after smearing. After energy smearing and selection, we sample source events with replacement from the backtracked trajectories weighted by Auger exposure and smear their directions in the tangent plane.

\begin{table}[!t]
\centering\small
\renewcommand{\arraystretch}{1.02}
\begin{tabular}{@{}p{.31\linewidth}p{.65\linewidth}@{}}
\toprule
Parameter & Setting\\
\midrule
Injection & $\gamma$, $\log_{10}(R_c/(10^{18}\,\mathrm{V}))$, relative emissivities of helium, nitrogen, silicon and iron (normalised to their sum)\\
S1 & $-1.47\quad 0.19\qquad (24.5,\ 68.1,\ 4.9,\ 2.5)$\\
S2 & $-1.99\quad 0.15\qquad (23.6,\ 72.1,\ 1.3,\ 3.1)$\\
\midrule
Pixelisation & $N_{\rm side}=128$\\
Source-bank sampling & $10^5$ nuclei per source and scenario, drawn from the spectrum after extragalactic propagation and before magnetic selection\\
Smearing & $\sigma_{\ln E}=0.05$, $\sigma=0.5^\circ$ per tangent axis for source events\\
\midrule
Turbulent field in training & Generator seeds: R1 (12345678), R2 (230938493), R3 (394820393)\\
Turbulent field in validation & Generator seeds: R4 (87654321), R5 (97842539)\\
\midrule
Weight regularization & $L_1$ coefficient $5.3\times10^{-5}$ and $L_2$ coefficient $4.93\times10^{-4}$\\
Loss & Categorical cross entropy\\
Optimizer & Adam (adaptive moment estimation), learning rate $10^{-3}$\\
Training skies & Each epoch uses $10\,048$ freshly generated skies. We update the weights 157 times per epoch, once per batch of 64 skies\\
Validation skies & After each epoch we evaluate the loss on the same set of 4096 skies\\
Stopping rule & Up to 400 epochs. Early stopping after 10 epochs without a decrease in validation loss exceeding $10^{-6}$\\
\bottomrule
\end{tabular}
\caption{Simulation and training parameters. Both fields use the same turbulence seeds. The order of outputs 1--6 follows table~\ref{tab:distances}.}
\label{tab:network}
\end{table}

We divide the sky into equal-area pixels using the Hierarchical Equal Area isoLatitude Pixelization (HEALPix) scheme. Each event is represented by the Galactic unit vector towards the centre of its HEALPix pixel \cite{Gorski_2005} and $1000/(E_{\rm rec}/\mathrm{EeV})^2$. The network uses two edge convolution (EdgeConv) blocks with eight nearest angular neighbours per event and two 120-channel layers per block with rectified linear unit (ReLU) activation.

During training we sample source counts on a logarithmic scale to represent small contributions more frequently. For skies with source events, we draw a galaxy and a field realisation independently and uniformly. We select the weights that minimise validation loss on R4 and R5.

The analysis code is available in the project repository~\cite{AnisoAugerAnalysis}.

\section{Individual-threshold results}
\label{app:individual}
Table~\ref{tab:individual} shows how the bounds change when a fraction is tested at the one-sided $2\sigma$ threshold for one galaxy ($p=0.02275$). The smaller threshold used in table~\ref{tab:bonf} accounts for testing six galaxies.
\begin{table}[!t]
\centering\small
\setlength{\tabcolsep}{3pt}
\begin{tabular*}{\linewidth}{@{\extracolsep{\fill}}lllrrrr@{}}
\toprule
 &  &  & \multicolumn{2}{c}{$L_{\rm eval}$ (\%)} & \multicolumn{2}{c}{$U_{\rm eval}$ (\%)} \\
\cmidrule(lr){4-5}\cmidrule(l){6-7}
Candidate & Field & Scenario & Median & Range & Median & Range \\
\midrule
\multirow{4}{*}{NGC~4945} & \multirow{2}{*}{KST24} & S1 & 1.63 & 1.44--1.67 & 7.51 & 7.29--7.89 \\
 &  & S2 & 1.56 & 1.52--1.67 & 7.59 & 7.25--7.82 \\
 & \multirow{2}{*}{JF12} & S1 & 1.18 & 1.18--1.21 & 6.03 & 5.84--6.22 \\
 &  & S2 & 1.21 & 1.18--1.21 & 6.03 & 5.92--6.22 \\
\midrule[0.35pt]
\multirow{4}{*}{Cen~A} & \multirow{2}{*}{KST24} & S1 & 3.34 & 3.15--3.42 & 11.04 & 10.40--11.23 \\
 &  & S2 & 3.15 & 3.07--3.38 & 10.93 & 10.28--11.16 \\
 & \multirow{2}{*}{JF12} & S1 & 2.24 & 2.13--2.35 & 7.40 & 7.40--7.82 \\
 &  & S2 & 2.24 & 2.13--2.35 & 7.51 & 7.40--7.89 \\
\midrule[0.35pt]
M81 & \multicolumn{2}{c}{All combinations} & \multicolumn{2}{c}{---} & \multicolumn{2}{c}{No bound} \\
\midrule[0.35pt]
\multirow{4}{*}{Circinus} & \multirow{2}{*}{KST24} & S1 & 1.40 & 1.33--1.67 & 7.93 & 7.17--9.03 \\
 &  & S2 & 1.44 & 1.33--1.48 & 7.97 & 7.06--9.15 \\
 & \multirow{2}{*}{JF12} & S1 & 1.10 & 0.95--1.18 & 6.15 & 5.20--6.34 \\
 &  & S2 & 1.06 & 0.95--1.21 & 6.19 & 5.24--6.38 \\
\midrule[0.35pt]
\multirow{4}{*}{NGC~5194} & \multirow{2}{*}{KST24} & S1 & \multicolumn{2}{c}{---} & 2.20 & 1.94--2.31 \\
 &  & S2 & \multicolumn{2}{c}{---} & 2.05 & 1.82--2.28 \\
 & \multirow{2}{*}{JF12} & S1 & \multicolumn{2}{c}{---} & 1.75 & 1.52--1.86 \\
 &  & S2 & \multicolumn{2}{c}{---} & 1.67 & 1.40--1.78 \\
\midrule[0.35pt]
\multirow{4}{*}{NGC~4258} & \multirow{2}{*}{KST24} & S1 & \multicolumn{2}{c}{---} & 0.83 & 0.65--1.82 \\
 &  & S2 & \multicolumn{2}{c}{---} & 0.83 & 0.65--1.97 \\
 & \multirow{2}{*}{JF12} & S1 & \multicolumn{2}{c}{---} & 0.49 & 0.49--0.53 \\
 &  & S2 & \multicolumn{2}{c}{---} & 0.49 & 0.49--0.61 \\
\bottomrule
\end{tabular*}
\caption{One-sided bounds on the fraction of detected events from each galaxy without multiplicity adjustment at threshold $\alpha$. Medians and ranges (minimum to maximum) refer to five turbulence realisations for each field and scenario. A dash marks outputs not selected by Holm. For M81 the upper test rejects even $n=0$, so the search yields no numerical upper bound.}
\label{tab:individual}
\end{table}

\FloatBarrier
\section{Numerical search and uncertainty}
\label{app:numerical}
The bisection used $50\,000$ background skies and 3000 skies per positive source count. For the upper bound we also tested the case in which all events come from the source.

How much would a bound change if we repeated the calculation with a fresh sample of simulated skies? Consider the lower bound. At each trial source count $0<n<N$ we count how many of the 3000 skies give a score at least as high as the observed score. For the upper bound we count skies with a score at or below the observed value. Near the bound, a few additional skies in the tail can change whether a given $n$ is accepted and thus shift the bound.

We estimate this variation separately for each bound between 0 and $100\%$, keeping the source, injection scenario, field model and turbulence realisation fixed. From the tail counts at trial values of $n$ near the bound, we fit a logistic curve $p(n)$ for the probability of falling in the relevant tail, using a binomial likelihood. We then repeat the integer bisection $30\,000$ times. At each step a single binomial draw gives the number of skies that would fall in the tail in 3000 trials with probability $p(n)$. At $n=0$ and $n=N=2635$ we retain the decisions of the original search. We take the standard deviation of the $30\,000$ resulting fractions as the numerical uncertainty on the bound.

For each field model and test threshold, we pool the uncertainties on the lower and upper bounds within each injection scenario and take their median. We then average the two medians for S1 and S2. At the individual threshold the typical uncertainty is 0.06 percentage points for KST24 and 0.05 for JF12. At the Bonferroni threshold the corresponding values are 0.13 and 0.10 percentage points.

For M81 the upper test rejects even a zero contribution. We therefore checked ten positive counts from one event to the full sample, for S1 and S2 in KST24 with R4 and R5. The upper-bound test gave $p_{\mathrm{up}}\leq 2.0\times10^{-4}$ at every tested source count.

\FloatBarrier

\end{document}